\documentclass[aps,prd,preprint,superscriptaddress,nofootinbib]{revtex4-1}

\usepackage[T1]{fontenc}
\usepackage{amsmath,amssymb,bm}
\usepackage{extarrows}
\usepackage{graphicx}
\usepackage{multirow}
\usepackage{slashed}
\usepackage[compat=1.1.0]{tikz-feynman}
\usepackage[hidelinks]{hyperref}

\newcommand{\nn}{\nonumber}
\newcommand{\beq}{
\begin{equation}}
  \newcommand{\eeq}{
\end{equation}}
\newcommand{\dd}{{\mathrm{d}}}
\newcommand{\ket}[1]{\left\lvert{#1}\right\rangle}
\newcommand{\ketc}[1]{\left\langle{#1}\right\lvert}
\newcommand{\expval}[1]{\left\langle{#1}\right\rangle}
\newcommand{\abs}[1]{\left\lvert{#1}\right\rvert}
\newcommand{\triplet}{\ensuremath{\mathbf{\bar{3}}\otimes\mathbf{3}}}
\newcommand{\sextet}{\ensuremath{\mathbf{6}\otimes\mathbf{\bar{6}}}}
\newcommand{\Tbc}{T_{bc\bar b\bar c}}
\newcommand{\mbar}{\overline{m}}

\begin{document}

\preprint{JLAB-THY-26-5096}

\title{Inclusive production of fully heavy $bc\bar b\bar c$ tetraquarks at the LHC}

\author{Feng Feng~\footnote{F.Feng@outlook.com}}
\affiliation{China University of Mining and Technology, Beijing 100083, China\vspace{0.2 cm}}
\affiliation{Institute of High Energy Physics, Chinese Academy of
Sciences, Beijing 100049, China\vspace{0.2 cm}}

\author{Yingsheng Huang~\footnote{yingsheng.huang@csu.edu.cn}}
\affiliation{{School of Physics, Central South University, Changsha 410083, China}}

\author{Yu Jia~\footnote{yjia@m.scnu.edu.cn}}
\affiliation{State Key Laboratory of Nuclear Physics and Technology,
Institute of Quantum Matter, South China Normal University, Guangzhou 510006, China}
\affiliation{Guangdong Basic Research Center of Excellence for Structure and Fundamental Interactions of Matter,
Guangdong Provincial Key Laboratory of Nuclear Science, Guangzhou 510006, China}

\author{Wen-Long Sang~\footnote{wlsang@swu.edu.cn}}
\affiliation{School of Physical Science and Technology, Southwest University, Chongqing 400700, P.R. China}

\author{Jia-Yue Zhang~\footnote{jzhang@jlab.org}}
\affiliation{Theory Center, Thomas Jefferson National Accelerator Facility, Newport News, VA 23606, USA}

\begin{abstract}
  We apply the nonrelativistic QCD (NRQCD) factorization approach to the inclusive hadroproduction of compact $S$-wave mixed-flavor fully-heavy tetraquarks $T_{bc\bar b\bar c}$ with $J^{PC}=0^{++},1^{++},1^{+-},2^{++}$. At lowest order in $\alpha_s$ and in the heavy quark velocity expansion, we construct the complete basis of NRQCD production operators and compute the corresponding short-distance coefficients via a perturbative matching procedure. We find that production is strongly dominated by $\mathbf{8}\otimes\mathbf{8}$ color-octet configurations in the singlet-octet basis, with each $J^{PC}$ channel largely governed by a single long-distance matrix element (LDME), despite the presence of multiple LDMEs. Using LDMEs estimated within two quark potential models, we predict the integrated production rates as well as the transverse-momentum and rapidity distributions at the LHC. The predicted rates are largest for the $0^{++}$ and $2^{++}$ states and imply substantial production yields, with the model dependence of the LDMEs primarily affecting the overall normalization rather than the kinematic shapes.
\end{abstract}

\maketitle

\section{Introduction}
\label{sec:introduction}

In 2020, the LHCb Collaboration observed a narrow structure near
$6.9~\mathrm{GeV}$ in the di-$J/\psi$ invariant-mass spectrum, now known as
$X(6900)$~\cite{LHCb:2020bwg}. Subsequent measurements by ATLAS and CMS
established a richer spectrum of structures in di-charmonium final
states~\cite{ATLAS:2023bft,CMS:2023owd}. More recently, a CMS angular analysis
favored spin two and positive parity for the observed structures, and a
higher-statistics analysis found significant interference among three
structures in the di-$J/\psi$ spectrum~\cite{CMS:2025fpt,CMS:2026tiu}.
These measurements make $X(6900)$ a prominent candidate for a compact
fully charmed tetraquark, denoted by $T_{4c}$.

Theoretical studies of fully heavy tetraquarks date back to the 1970s
and early 1980s~\cite{Iwasaki:1976cn,Chao:1980dv,Ader:1981db}.
Like heavy quarkonia, compact fully heavy tetraquarks admit a
nonrelativistic description in which the heavy-quark masses provide
short-distance scales and the leading valence configuration consists
entirely of heavy quarks and antiquarks. This motivates an expansion in
the relative heavy-quark velocity $v$ and the use of nonrelativistic QCD
(NRQCD) to separate short-distance production from hadron
formation~\cite{Bodwin:1994jh,Feng:2020riv}.

The production of $T_{4c}$ has been studied using quark-hadron duality~\cite{Berezhnoy:2011xy},
color evaporation~\cite{Carvalho:2015nqf}, single- and double-parton
scattering~\cite{Maciula:2020wri,Abreu:2023wwg}, and coalescence in
heavy-ion collisions~\cite{Zhao:2020nwy}.
Perturbative calculations in the NRQCD framework cover fixed-order
hadroproduction~\cite{Zhang:2020hoh,Zhu:2020xni,Feng:2023agq,Belov:2024qyi},
including NLO QCD corrections and soft-gluon resummation at low $p_T$~\cite{Wang:2025hex}.
At large $p_T$, the leading-power description uses gluon, charm-quark,
and light-quark fragmentation functions~\cite{Feng:2020riv,Bai:2024ezn,Bai:2024flh},
with applications to tetraquark-plus-jet production~\cite{Celiberto:2026kks}
and forward production~\cite{Celiberto:2025vra}.
Other studies address production in $e^+e^-$
annihilation~\cite{Feng:2020qee,Huang:2021vtb,Liang:2025wbt},
photon-induced reactions~\cite{Feng:2023ghc,Paryev:2026lvf,Goncalves:2021ytq,Esposito:2021ptx,Liu:2025mxv,Chen:2026mrj},
and Higgs- and weak-boson decays~\cite{Ma:2025ryo,Martynenko:2025afa}.

The hidden-bottom, hidden-charm tetraquark $\Tbc$, with valence
content $bc\bar b\bar c$, extends this program to a system with
unequal heavy-quark masses. Early calculations used nonrelativistic potentials and
chromomagnetic interactions~\cite{Berezhnoy:2011xn,Wu:2016vtq,Liu:2019zuc,Chen:2019vrj,Weng:2020jao}.
Subsequent work has employed four-body bound-state and resonance
methods~\cite{Gordillo:2020sgc,Yang:2021hrb,An:2022qpt,Zhang:2022qtp,Wu:2024hrv,Wang:2026gch},
as well as diquark-antidiquark and Bethe-Salpeter
descriptions~\cite{Zhu:2020xni,Wang:2025apq,Xia:2025mgk,Likene:2026pga}.
QCD sum rules have been used to study its spectrum, stability, and
strong decays for several spin and parity
assignments~\cite{Yang:2021zrc,Chen:2022mcr,Agaev:2024wvp,Agaev:2024mng,Agaev:2024qbh}.
The nearby bottomonium-charmonium and $B_c^{(*)+}B_c^{(*)-}$
thresholds have also motivated coupled-channel calculations and
sum-rule studies of molecular
configurations~\cite{Ortega:2025lmo,Agaev:2025wdj,Agaev:2025fwm,Agaev:2025nkw}.
These approaches place different states near or above the relevant
thresholds and lead to different conclusions about their stability
and possible resonance poles.

Production studies of $\Tbc$ include early estimates of its
observability in the $J/\psi\,\Upsilon$ channel, gluon fusion
$gg\to\Tbc$, double-parton scattering in $pp$ and $pA$ collisions,
heavy-quark fragmentation in direct multiquark and
diquark-based models, and the exclusive process
$e^+e^-\to\Tbc+\gamma$~\cite{Berezhnoy:2011xn,Zhu:2020xni,Abreu:2023wwg,Bulhoes:2026obh,Liang:2025wbt}.
These studies motivate a calculation of the inclusive
hadroproduction of compact $S$-wave states at finite $p_T$, retaining
the full dependence on the two heavy-quark masses in the
short-distance coefficients (SDCs).

In this work, we apply NRQCD factorization to the inclusive
production of compact $S$-wave $\Tbc$ states with
$J^{PC}=0^{++},1^{++},1^{+-},2^{++}$ at lowest order in $\alpha_s$ and $v$.
We construct the production operators in a
basis of color-singlet and color-octet $b\bar b$ and $c\bar c$ pairs
and compute the corresponding SDCs for hadroproduction at nonzero
$p_T$. We examine the relative sizes of the color and spin
channels and analyze the high-energy behavior of the dominant
SDCs. Using long-distance matrix elements estimated from two
potential models, we predict integrated cross sections and
transverse-momentum and rapidity distributions at the LHC.

The remainder of this paper is organized as follows.
Section~\ref{sec:nrqcd} presents the NRQCD factorization formula.
Section~\ref{sec:sdes} describes the matching calculation and
analyzes the SDCs. Section~\ref{sec:phenomenology} presents the
LHC predictions, and Sec.~\ref{sec:summary} summarizes our results.
Appendix~\ref{app:diquark} gives the operators in the
diquark-antidiquark basis and the transformation of the SDCs
between the two bases. Appendix~\ref{app:allstates} collects the
transverse-momentum and rapidity distributions for all four
$J^{PC}$ channels.

\section{NRQCD factorization for $\Tbc$ hadroproduction}
\label{sec:nrqcd}

In the collinear factorization,
the inclusive $\Tbc$ production rate in hadronic collisions can be expressed as
\begin{align}
  \dd\sigma(p p & \rightarrow \Tbc+X)=\sum_{i, j=q, g} \int_0^1 \dd x_1 \dd x_2 f_{i / p}\left(x_1\right)
  f_{j / p}\left(x_2\right) \dd\hat{\sigma}({ij\to \Tbc+X}),
  \label{QCD:factorization:theorem}
\end{align}
where $f_{i/p}(x)$ denotes the parton distribution function (PDF) of the parton $i$ inside the proton.
$\hat{\sigma}({ij\to \Tbc+X})$ is the partonic cross section for the $ij\to \Tbc+X$ channel. We have suppressed the factorization scale $\mu_F$ dependence in both the PDF and partonic cross section.
If we are interested in the $\Tbc$ production with not overly large $p_T$,
since the gluon density strongly dominates over the quark density at small $x$,
it suffices to only consider gluon-gluon fusion and neglect the $q\bar{q}$ channel.

In order to form a $\Tbc$, the two heavy quark pairs must be produced close to each other, within a
distance of order $1/m_Q$, where $m_Q$ denotes the mass of the bottom quark or charm quark.
This hard process can be separated from the subsequent binding of the four quarks, which
proceeds at a much longer distance scale.
NRQCD factorization therefore allows one further to express $\dd\hat\sigma$ in terms of the short-distance
coefficients (SDCs), which are calculable in perturbation theory, and the long-distance matrix
elements (LDMEs), which encode the nonperturbative binding.

At lowest order in $v$, the partonic differential cross section can be expressed as
\beq
\frac{\dd\hat\sigma(gg\to \Tbc^{(J^{PC})}+X)}{\dd\hat t}=\frac{1}{\mbar^{13}}
\sum_{n,n'}F^{[J^{PC}]}_{n,n'}\,
\expval{O^{(J^{PC})}_{n,n'}},
\label{eq:FO:factorization}
\eeq
where $\hat{t}$ is the usual partonic Mandelstam variable, $J^{PC}$ denotes the quantum number of $\Tbc$, $\mbar=(m_b+m_c)/2$ with the mass of $\Tbc$ being $M=4\mbar$,
and $F^{[J^{PC}]}_{n,n'}$ signify the dimensionless SDCs.
The NRQCD production operators are defined by
\beq
O^{(J^{PC})}_{n,n'}=\mathcal{O}_{n}^{(J)}\sum_X\ket{\Tbc^{(J^{PC})}+X}\ketc{\Tbc^{(J^{PC})}+X}\,
\mathcal{O}_{n'}^{(J)\dagger},
\eeq
where $n$ and $n'$ label the color-spin configurations of the four-quark operators.
Since the four quarks are distinguishable, it is convenient to specify the color-spin
configurations by the products of the $b\bar b$ and $c\bar c$ bilinears.
In the singlet-octet basis, the four-quark operators are constructed as
\begin{subequations}
  \begin{alignat}{2}
    &\mathcal{O}^{(0)}_{K[00]}=-\frac{1}{2}\,
    [\chi_b^{c\dagger}\psi_b^{a}]\,[\chi_c^{d\dagger}\psi_c^{b}]\;\mathcal{C}^{ab;cd}_K,
    &&\qquad J^{PC}=0^{++}
    \\
    &\mathcal{O}^{(0)}_{K[11]}=\frac{1}{2\sqrt3}\,
    [\chi_b^{c\dagger}\sigma^i\psi_b^{a}]\,[\chi_c^{d\dagger}\sigma^i\psi_c^{b}]\;\mathcal{C}^{ab;cd}_K,
    &&\qquad J^{PC}=0^{++}
    \\
    &\mathcal{O}^{i;(1)}_{K[01]}=-\frac{1}{2}\,
    [\chi_b^{c\dagger}\psi_b^{a}]\,[\chi_c^{d\dagger}\sigma^i\psi_c^{b}]\;\mathcal{C}^{ab;cd}_K,
    &&\qquad J^{PC}=1^{+-}
    \\
    &\mathcal{O}^{i;(1)}_{K[10]}=-\frac{1}{2}\,
    [\chi_b^{c\dagger}\sigma^i\psi_b^{a}]\,[\chi_c^{d\dagger}\psi_c^{b}]\;\mathcal{C}^{ab;cd}_K,
    &&\qquad J^{PC}=1^{+-}
    \\
    &\mathcal{O}^{i;(1)}_{K[11]}=-\frac{i}{2\sqrt2}\,\epsilon^{ijk}\,
    [\chi_b^{c\dagger}\sigma^j\psi_b^{a}]\,[\chi_c^{d\dagger}\sigma^k\psi_c^{b}]\;\mathcal{C}^{ab;cd}_K,
    &&\qquad J^{PC}=1^{++}
    \\
    &\mathcal{O}^{ij;(2)}_{K[11]}=-\frac{1}{2}\,\Gamma^{ij;kl}\,
    [\chi_b^{c\dagger}\sigma^k\psi_b^{a}]\,[\chi_c^{d\dagger}\sigma^l\psi_c^{b}]\;\mathcal{C}^{ab;cd}_K,
    &&\qquad J^{PC}=2^{++}
  \end{alignat}
  \label{NRQCD:composite:operators}
\end{subequations}
where $\psi_Q$ and $\chi_Q^\dagger$ represent the two-component fields that annihilate a heavy quark
$Q$ and a heavy antiquark $\bar{Q}$, respectively.
The label $K=1$ and $8$ specify the color tensors $\mathbf1\otimes\mathbf1$ and $\mathbf8\otimes\mathbf8$ configurations respectively.
The color tensors for the $\mathbf1\otimes\mathbf1$ and $\mathbf8\otimes\mathbf8$ configurations, and the color tensors projectors
are given by
\beq
\mathcal{C}^{ab;cd}_{1}=\frac{\delta^{ac}\delta^{bd}}{N_c},
\qquad
\mathcal{C}^{ab;cd}_{8}=-\frac{2}{\sqrt{N_c^2-1}}\,(T^A)^{ca}(T^A)^{db}.
\label{color:tensor}
\eeq
The label $[S_1S_2]$ denotes the spins $S_1$
and $S_2$ of the $b\bar b$ and $c\bar c$ pairs, which are coupled to the total spin $J$, with the symmetric traceless tensor defined as
\beq
\Gamma^{ij;kl}=\frac12(\delta^{ik}\delta^{jl}+\delta^{il}\delta^{jk}-\frac23\delta^{ij}\delta^{kl}).
\eeq

The parity and charge parity quantum numbers of the operators in Eq.~\eqref{NRQCD:composite:operators} can be readily obtained by noticing the transformations
\begin{align}
  &\psi_Q(t,x)\xrightarrow{P} \psi_Q(t,-x),\quad  \chi_Q(t,x)\xrightarrow{P} -\chi_Q(t,-x),\\
  &\psi_Q(t,x)\xrightarrow{C} -i\sigma^2\chi_Q^*(t,x),\quad  \chi_Q(t,x)\xrightarrow{C} i\sigma^2 \psi_Q^*(t,x).
\end{align}

Alternatively, one may specify the color-spin configurations in the diquark-antidiquark basis
$(bc)(\bar b\bar c)$, which is commonly adopted in the potential models.
The two bases are related by an orthogonal Fierz transformation, which is given in
Appendix~\ref{app:diquark}.

\section{Determination of the SDCs}
\label{sec:sdes}

In the previous section, we applied the NRQCD factorization framework to $\Tbc$ production at the LHC and specified the relevant NRQCD operators. Phenomenological predictions based on Eq.~\eqref{eq:FO:factorization} require two ingredients: the SDCs $F^{[J^{PC}]}_{n,n'}$ and the LDMEs $\expval{O^{(J^{PC})}_{n,n'}}$. While the LDMEs encode the nonperturbative hadronization of the tetraquark, the SDCs describe the short-distance production of the four heavy quarks and are insensitive to IR physics. Consequently, we can determine the SDCs via perturbative matching.
\subsection{Matching the SDCs}
Since the SDCs do not depend on the bound-state dynamics, they can be determined by replacing the
$\Tbc$ with a fictitious state $\ket{[b\bar b][c\bar c]}$, which consists of four free heavy quarks with
the same color and spin configuration as the physical $\Tbc$, and comparing the perturbative QCD and NRQCD calculations on both sides of Eq.~\eqref{eq:FO:factorization}.

At lowest order in $v$, we set the momenta of the four constituents of the state $\ket{[b\bar b][c\bar c]}$ to be:
\beq
p_b=p_{\bar b}=\frac r2\,P,\quad p_c=p_{\bar c}=\frac{1-r}{2}\,P,\quad
r\equiv\frac{m_b}{m_b+m_c},
\label{eq:kinematics}
\eeq
where $P$ denotes the total momentum of the tetraquark.

On the QCD side, we employ the covariant projector method to project out the amplitude with the
desired color, spin and total angular momentum quantum numbers~\cite{Feng:2020riv}.
Concretely speaking, we make the following replacement in the amplitude for $b\bar{b}$ and $c\bar{c}$ pair production:
\beq
\bar u^a_i(p_b)\,v^c_k(p_{\bar b})\,\bar u^b_j(p_c)\,v^d_l(p_{\bar c})
\to
\big(\Pi^{(S_1)}_{\mu}\big)_{ki}\,\big(\Pi^{(S_2)}_{\nu}\big)_{lj}\,
\mathcal{C}^{ab;cd}_K\,\mathcal{P}_J^{\mu\nu},
\label{eq:projector:replacement}
\eeq
where $S_1$ and $S_2$ denote the spins of the $b\bar{b}$ and $c\bar{c}$ pairs, respectively, and the nonrelativistically normalized spin projectors are
\beq
\Pi^{(0)}=\frac{(\slashed{P}-M)\gamma_5}{2\sqrt2\,M},\qquad
\Pi^{(1)}_{\mu}=\frac{(M-\slashed{P})\gamma_{\mu}}{2\sqrt2\,M},
\eeq
and $\mathcal{P}_J^{\mu\nu}$ couples the spins of the
$b\bar b$ and $c\bar c$ pairs into total angular momentum $J$ covariantly~\cite{Braaten:2002fi}.
For $S_1=S_2=1$, we have
\beq
\mathcal{P}_0^{\mu\nu}=-\frac{1}{\sqrt3}\,\eta^{\mu\nu},\qquad
\mathcal{P}_1^{\mu\nu}=-\frac{i}{\sqrt2\,M}\,\epsilon^{\mu\nu\rho\sigma}\varepsilon^*_{\rho}P_{\sigma},\qquad
\mathcal{P}_2^{\mu\nu}=\varepsilon^{*\mu\nu},
\label{eq:spin:coupling}
\eeq
where $\eta^{\mu\nu}=-g^{\mu\nu}+P^\mu P^\nu/M^2$, $\epsilon^{0123}=+1$, and $\varepsilon^\mu$ and
$\varepsilon^{\mu\nu}$ are the polarization vector and tensor of $\Tbc$.
For the remaining spin configurations, we have $\mathcal{P}_1^{\nu}=\varepsilon^{*\nu}$ for $[01]$,
$\mathcal{P}_1^{\mu}=\varepsilon^{*\mu}$ for $[10]$, and $\mathcal{P}_0=1$ for $[00]$.
Since all the $\mathcal{P}_J^{\mu\nu}$ are transverse to $P$, the unphysical timelike polarization of
each spin-triplet pair is automatically projected out.

Using the NRQCD operators defined in Eq.~\eqref{NRQCD:composite:operators}, the perturbative LDMEs evaluated at lowest order in $v$ and $\alpha_s$ are given by
\beq
\sum_{\rm pol}\langle 0|\mathcal{O}_{n}^{(J)}\ket{([b\bar b][c\bar c])^J_{n}}\ketc{([b\bar b][c\bar c])^{J}_{n'}}\,
\mathcal{O}_{n'}^{(J)\dagger}|0\rangle=2J+1.
\eeq
Here, $\ket{([b\bar b][c\bar c])^J_n}$ denotes a free four-quark state with the same quantum numbers as those of the NRQCD operator $\mathcal{O}_{n}^{(J)}$, and the sum runs over its $2J+1$ polarization states.

Matching the perturbative QCD calculation onto the NRQCD factorization formula, we straightforwardly obtain the SDCs:
\beq
F^{[J^{PC}]}_{n,n'}=\mbar^{13}\,\frac{2M}{2J+1}\,\frac{1}{16\pi\hat s^2}\,
\frac{1}{256}\sum_{\rm pol,\,col}\mathcal{A}^{(J)}_{n}\mathcal{A}^{*(J)}_{n'},
\label{eq:matching}
\eeq
where $\mathcal{A}^{(J)}_{n}$ denotes the production amplitude for the free four-quark state $|([b\bar b][c\bar c])^J_n\rangle$. The factor $1/256$ accounts for averaging over the colors and polarizations of the two incoming gluons. The factor $2M$ arises from converting the nonrelativistic normalization of the tetraquark state into the relativistic normalization used in the phase-space integration.

\begin{figure}[tbp]
  \centering
  \begin{tikzpicture}[baseline=(current bounding box.center),scale=0.9,transform shape]
    \begin{feynman}
      \vertex (g1) at (0,1.45) {\(g\)};
      \vertex (g2) at (0,-1.0) {\(g\)};
      \vertex (p1) at (3.0,1.45);
      \vertex (p2) at (3.0,0.95);
      \vertex (q1) at (3.0,0.25);
      \vertex (q2) at (3.0,-1.0);
      \vertex (q3) at (4.2,-1.0);
      \vertex (B) at (5.45,1.45);
      \vertex (Bb) at (5.45,0.95);
      \vertex (C) at (5.45,0.25);
      \vertex (Cb) at (5.45,-0.25);
      \vertex (g3) at (5.4,-1.0) {\(g\)};
      \diagram*{
        (g1) -- [gluon] (p1),
        (Bb) -- [fermion, edge label={\(\bar b\)}] (p2) -- [fermion] (p1) -- [fermion, edge label={\(b\)}] (B),
        (p2) -- [gluon] (q1),
        (g2) -- [gluon] (q2),
        (Cb) -- [fermion, edge label'={\(\bar c\)}] (q3) -- [fermion] (q2) -- [fermion] (q1)
        -- [fermion, edge label'={\(c\)}] (C),
        (q3) -- [gluon] (g3),
      };
    \end{feynman}
    \draw[fill=gray!35,draw=black] (5.45,0.6) ellipse (0.32cm and 1.2cm);
    \node at (6.3,0.6) {\(\Tbc\)};
  \end{tikzpicture}
  \caption{One typical Feynman diagram for $gg\to\Tbc+g$.}
  \label{fig:diagrams}
\end{figure}
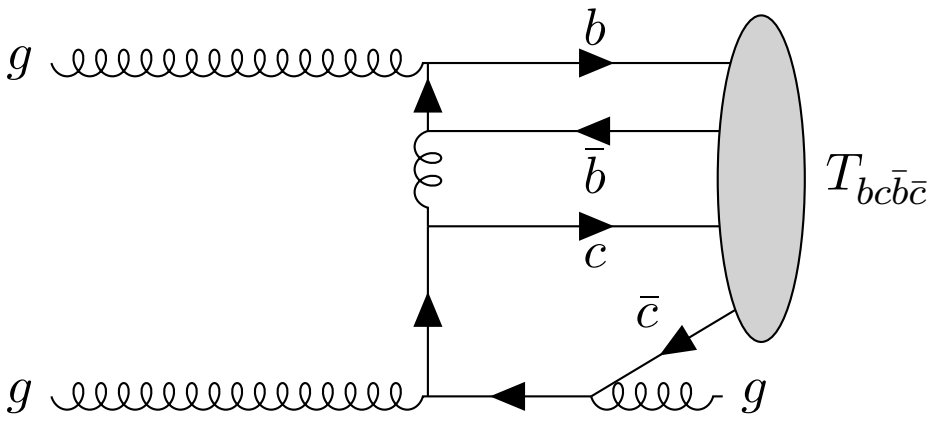

\subsection{Computational techniques}

We perform the calculations in the Feynman gauge for convenience. The Feynman diagrams and the corresponding amplitudes for the partonic process $gg\to [b\bar b][c\bar c]+g$ are generated using the package \texttt{FeynArts}~\cite{Hahn:2000kx}. At tree level, there are 341 Feynman diagrams, one representative example of which is shown in Fig.~\ref{fig:diagrams}.

We employ appropriate projectors to extract the color, spin, and total angular-momentum quantum numbers of the $[b\bar b][c\bar c]$ state. The resulting trace algebra and Lorentz contractions are then handled using \texttt{FeynCalc}~\cite{Shtabovenko:2023idz} and \texttt{FormLink}~\cite{Feng:2012tk}, which interfaces with \texttt{FORM}~\cite{Ruijl:2017dtg}.

The SDCs are determined using the matching procedure described in the previous subsection. Their complete analytic expressions are too lengthy to be presented in the main text. The conversion of the SDCs from the singlet-octet basis to the diquark-antidiquark basis is straightforward and can be achieved using the basis transformation given in Eq.~\eqref{eq:fierz}. For the convenience of the reader, we provide the analytic expressions for the various SDCs in the electronic supplementary material.

As a nontrivial check, in the equal-mass limit $r=1/2$ we compare our SDCs with the $T_{4c}$ coefficients of Ref.~\cite{Feng:2023agq}, as detailed in Appendix~\ref{app:diquark}.

\subsection{SDCs analysis}

Compared with the diquark-antidiquark basis,
the tree-level SDCs $gg\to\Tbc+g$ at $\mathcal{O}(\alpha_s^5)$ exhibit a surprisingly simple structure in the singlet-octet basis.

At this order, the color-singlet spin-triplet configuration $1[11]$ vanishes due to $C$ parity conservation. Each color-singlet ${}^3S_1$ heavy quark-antiquark pair is $C$-odd and requires at least three gluon attachments. Such topologies first appear at $\mathcal{O}(g_s^6)$, which at tree level requires an additional gluon in the final state (e.g., $gg\to\Tbc+gg$).

This selection rule immediately simplifies the $C$-even channels. As shown in Eq.~\eqref{NRQCD:composite:operators}, only $1[11]$ and $8[11]$ appear for $J^{PC}=1^{++}$ and $2^{++}$. With $1[11]$ absent, each channel depends on a single LDME and has only one nonvanishing SDC:
\beq
F^{[J^{++}]}_{n,n'}=F_J\,\delta_{n,8[11]}\,\delta_{n',8[11]},
\qquad J=1,2.
\label{eq:FO:so:rank:one}
\eeq

For $J^{PC}=0^{++}$, removing $1[11]$ still leaves three configurations ($1[00]$, $8[00]$, and $8[11]$), corresponding to six independent nonvanishing SDCs. At large $p_T$, they exhibit a clear power-law hierarchy:
\beq
\begin{aligned}
  F^{[0^{++}]}_{8[11],8[11]} \sim p_T^{-6}, \qquad
  F^{[0^{++}]}_{1[00],8[11]},\; F^{[0^{++}]}_{8[00],8[11]} &\sim p_T^{-8}, \\
  F^{[0^{++}]}_{1[00],1[00]},\; F^{[0^{++}]}_{8[00],8[00]},\; F^{[0^{++}]}_{1[00],8[00]} &\sim p_T^{-10}.
\end{aligned}
\eeq
Already at $p_T=10~\mathrm{GeV}$, the interfering SDCs are smaller in magnitude than $F^{[0^{++}]}_{8[11],8[11]}$ by more than an order of magnitude, while the purely spin-singlet SDCs are suppressed by more than two orders of magnitude. Owing to the steeper $p_T$ falloffs above, this hierarchy becomes even more pronounced at higher $p_T$.
This hierarchy stems from the underlying production mechanism: a color-octet ${}^3S_1^{(8)}$ pair carries the same quantum numbers as a gluon and can be produced directly from a single virtual gluon, whereas spin-singlet pairs require more complicated hard-scattering topologies and are power-suppressed at high $p_T$. Diagrams in which both the $b\bar b$ and $c\bar c$ pairs are produced via single virtual gluons therefore contribute exclusively to $8[11]$.

Finally, for the $C$-odd $1^{+-}$ channel, all four operators in Eq.~\eqref{NRQCD:composite:operators} contribute, yielding ten independent nonvanishing SDCs. At large $p_T$, the purely color-octet SDCs ($8[01]$, $8[10]$, and their interference) scale as $p_T^{-8}$, whereas all remaining ones involving $1[01]$ or $1[10]$ scale as $p_T^{-10}$. Within the dominant octet-octet block, the $8[01]$ configuration stands out: at $p_T=10~\mathrm{GeV}$, $F^{[1^{+-}]}_{8[01],8[01]}$ exceeds $F^{[1^{+-}]}_{8[01],8[10]}$ by roughly an order of magnitude and every other SDC by more than an order of magnitude. As in the $0^{++}$ case, the color-octet channels $8[01]$ and $8[10]$ benefit from coupling the ${}^3S_1^{(8)}$ pair directly to a single virtual gluon, whereas the color-singlet channels $1[01]$ and $1[10]$ are power-suppressed at high $p_T$. Between the two octet configurations, $8[01]$ is favored over $8[10]$ because the lighter $c\bar c$ pair carries the ${}^3S_1^{(8)}$ quantum numbers and is produced through a virtual gluon of lower virtuality.

It is also instructive to examine the asymptotic behavior of the SDCs in the kinematic regime where all Mandelstam invariants are large, i.e., $\hat s,-\hat t,-\hat u\gg M^2$. We find that the $\mathbf8\otimes\mathbf8$ configurations dominate in this limit. Explicitly, the SDCs for the $C$-even tetraquarks reduce to
\beq
F^{[J^{++}]}_{8[11],8[11]}\to\frac{\pi^4\alpha_s^5\,a_J(\kappa)}{\kappa^6(8+\kappa)^2}\,
\frac{\mbar^{6}\,(\hat s^2+\hat s\hat t+\hat t^2)^4}{\hat s^5(-\hat t)^3(-\hat u)^3},
\label{eq:asym:even}
\eeq
where $\kappa\equiv 4r(1-r)$, and the functions $a_J(\kappa)$ are given by
\begin{align}
  a_0(\kappa)&=\frac{(144-22\kappa+19\kappa^2)^2}{9},\qquad
  a_1(\kappa)=\frac{2(1-\kappa)(72-23\kappa)^2}{9},\nn\\
  a_2(\kappa)&=\frac{145152-2880\kappa+17884\kappa^2-1652\kappa^3+49\kappa^4}{90}.
  \label{eq:asym:even:aJ}
\end{align}
It is worth noting that $a_1$ is proportional to $1-\kappa=(1-2r)^2$, implying that the leading asymptotic contribution to the $1^{++}$ SDC vanishes in the equal-mass limit.

Similarly, the SDC matrix for the $1^{+-}$ tetraquark in the subspace spanned by the $8[01]$ and $8[10]$ configurations reduces to
\beq
\begin{pmatrix}
  F^{[1^{+-}]}_{8[01],8[01]} & F^{[1^{+-}]}_{8[01],8[10]} \\
  F^{[1^{+-}]}_{8[10],8[01]} & F^{[1^{+-}]}_{8[10],8[10]}
\end{pmatrix}
\to\pi^4\alpha_s^5\,
\frac{\mbar^{8}\,(\hat s^2+\hat s\hat t+\hat t^2)^2}{\hat s^4\hat t^2\hat u^2}
\begin{pmatrix}1470.&209.9\\209.9&36.04
\end{pmatrix},
\label{eq:asym:odd}
\eeq
where we have taken $r=49/64$, corresponding to $m_b=4.9~\mathrm{GeV}$ and $m_c=1.5~\mathrm{GeV}$.

From Eqs.~\eqref{eq:asym:even} and \eqref{eq:asym:odd}, one readily observes that, in the large-$p_T$ limit, the partonic differential cross sections scale as $p_T^{-6}$ for the $C$-even tetraquarks and as $p_T^{-8}$ for the $C$-odd tetraquark. This power-law hierarchy is identical to that observed in the production of fully charmed tetraquarks $T_{4c}$~\cite{Feng:2023agq}.

\section{Phenomenology of $\Tbc$ production at the LHC}
\label{sec:phenomenology}

\subsection{LDMEs and input parameters}
With the NRQCD factorization formula in place and the perturbative SDCs
determined in Sec.~\ref{sec:sdes}, the only remaining ingredient needed for
phenomenological predictions is the nonperturbative LDMEs. Ideally, these
matrix elements would be computed from lattice QCD or extracted from
experimental data. In the absence of either, we resort to phenomenological
potential models and use the vacuum saturation approximation to express the LDMEs
in terms of the wave functions at the origin~\cite{Feng:2020riv,Feng:2020qee,Huang:2021vtb}:
\beq
\expval{O^{(J^{PC})}_{n,n'}}\approx(2J+1)\,\psi_{n}(\mathbf 0)\,\psi^*_{n'}(\mathbf 0),
\label{eq:LDME:wf}
\eeq
where $\psi_{n}(\mathbf 0)$ denotes the four-body wave function at the origin
for the color-spin configuration $n$, and the factor $2J+1$ arises from summing
over the $\Tbc$ polarizations. We use two potential models to estimate these wave functions.

For Model~I, we adopt the potential and Gaussian expansion method of
Yang, Ping, and Segovia~\cite{Yang:2021hrb}. Since the authors do not report
the wave functions at the origin, we solve the four-body Schr\"odinger equation
to obtain them. Our calculated masses agree with the published values within
$2~\mathrm{MeV}$. For Model~II, we use the wave functions at the origin provided by the authors of
Ref.~\cite{Wang:2026gch}.

Since both models are formulated in the diquark-antidiquark basis, we transform
their wave functions at the origin into the singlet-octet basis using the Fierz
relation in Eq.~\eqref{eq:fierz}. The resulting masses and LDMEs are listed in
Table~\ref{tab:ldmes}. Within each $J^{PC}$ sector, we label
the states by Roman numerals in order of decreasing production cross section
rather than mass.

\begin{table}[tbp]
  \fontsize{9}{10}\selectfont
  \setlength{\tabcolsep}{1.5pt}
  \caption{Masses (in MeV) and LDMEs $\expval{O^{(J^{PC})}_{n,n'}}$ (in $10^{-3}~\mathrm{GeV}^9$) of the
    $\Tbc$ states in Models~I and II.
    Within each $J^{PC}$ sector, the states are labeled by Roman numerals in order of decreasing
    production cross section.
    The columns are labeled by $nn'$, with the operators numbered in the order
    $(1[00],1[11],8[00],8[11])$ for $0^{++}$, $(1[01],1[10],8[01],8[10])$ for $1^{+-}$, and
    $(1[11],8[11])$ for $1^{++}$ and $2^{++}$.
  Since the matrices are real and symmetric, only the entries with $n\le n'$ are shown.}
  \label{tab:ldmes}
  \begin{ruledtabular}
    \begin{tabular}{cccccccccccc}
      State & Mass & \multicolumn{10}{c}{$\expval{O_{n,n'}}$} \\
      \hline
      \multicolumn{12}{c}{Model~I} \\
      \hline
      $0^{++}$ & & $11$ & $12$ & $13$ & $14$ & $22$ & $23$ & $24$ & $33$ & $34$ & $44$ \\
      $0^{++}_{\rm I}$ & $12882$ & $0.00345$ & $-0.00453$ & $0.0155$ & $-0.0641$ & $0.00594$ & $-0.0203$ & $0.0841$ & $0.0696$ & $-0.288$ & $1.19$ \\
      $0^{++}_{\rm II}$ & $12706$ & $2.82$ & $-0.0173$ & $-0.0986$ & $0.615$ & $0.000106$ & $0.000603$ & $-0.00376$ & $0.00344$ & $-0.0215$ & $0.134$ \\
      $0^{++}_{\rm III}$ & $12820$ & $0.000678$ & $0.0243$ & $0.00750$ & $-0.00319$ & $0.870$ & $0.269$ & $-0.114$ & $0.0830$ & $-0.0353$ & $0.0150$ \\
      $0^{++}_{\rm IV}$ & $12951$ & $0.00586$ & $-0.00323$ & $0.0556$ & $0.00863$ & $0.00178$ & $-0.0307$ & $-0.00476$ & $0.527$ & $0.0818$ & $0.0127$ \\
      \hline
      $1^{++}$ & & $11$ & $12$ & $22$ &  &  &  &  &  &  &  \\
      $1^{++}_{\rm I}$ & $12909$ & $0.00288$ & $0.0913$ & $2.89$ &  &  &  &  &  &  &  \\
      $1^{++}_{\rm II}$ & $12827$ & $2.54$ & $-0.0869$ & $0.00298$ &  &  &  &  &  &  &  \\
      \hline
      $2^{++}$ & & $11$ & $12$ & $22$ &  &  &  &  &  &  &  \\
      $2^{++}_{\rm I}$ & $12960$ & $0.00704$ & $0.142$ & $2.86$ &  &  &  &  &  &  &  \\
      $2^{++}_{\rm II}$ & $12829$ & $4.24$ & $-0.106$ & $0.00264$ &  &  &  &  &  &  &  \\
      \hline
      $1^{+-}$ & & $11$ & $12$ & $13$ & $14$ & $22$ & $23$ & $24$ & $33$ & $34$ & $44$ \\
      $1^{+-}_{\rm I}$ & $12933$ & $0.00723$ & $0.00592$ & $0.101$ & $0.0824$ & $0.00484$ & $0.0830$ & $0.0674$ & $1.42$ & $1.15$ & $0.938$ \\
      $1^{+-}_{\rm II}$ & $12949$ & $0.00300$ & $-0.00216$ & $0.0460$ & $-0.0552$ & $0.00156$ & $-0.0332$ & $0.0398$ & $0.705$ & $-0.846$ & $1.02$ \\
      $1^{+-}_{\rm III}$ & $12758$ & $0.00112$ & $0.0851$ & $-0.00932$ & $-0.00166$ & $6.47$ & $-0.709$ & $-0.126$ & $0.0777$ & $0.0138$ & $0.00246$ \\
      $1^{+-}_{\rm IV}$ & $12782$ & $3.33$ & $-0.0957$ & $-0.124$ & $-0.464$ & $0.00275$ & $0.00356$ & $0.0133$ & $0.00461$ & $0.0172$ & $0.0646$ \\
      \hline
      \multicolumn{12}{c}{Model~II} \\
      \hline
      $0^{++}$ & & $11$ & $12$ & $13$ & $14$ & $22$ & $23$ & $24$ & $33$ & $34$ & $44$ \\
      $0^{++}_{\rm I}$ & $12752$ & $0.703$ & $-0.496$ & $-0.837$ & $1.27$ & $0.349$ & $0.590$ & $-0.897$ & $0.996$ & $-1.51$ & $2.31$ \\
      $0^{++}_{\rm II}$ & $12853$ & $0.988$ & $0.133$ & $-1.21$ & $-0.840$ & $0.0180$ & $-0.163$ & $-0.113$ & $1.48$ & $1.03$ & $0.714$ \\
      $0^{++}_{\rm III}$ & $12985$ & $0.501$ & $-1.14$ & $0.280$ & $-0.525$ & $2.61$ & $-0.640$ & $1.20$ & $0.157$ & $-0.293$ & $0.550$ \\
      $0^{++}_{\rm IV}$ & $12936$ & $1.92$ & $0.902$ & $1.63$ & $0.648$ & $0.424$ & $0.764$ & $0.304$ & $1.38$ & $0.548$ & $0.218$ \\
      \hline
      $1^{++}$ & & $11$ & $12$ & $22$ &  &  &  &  &  &  &  \\
      $1^{++}_{\rm I}$ & $12862$ & $2.60$ & $-3.70$ & $5.26$ &  &  &  &  &  &  &  \\
      $1^{++}_{\rm II}$ & $12945$ & $6.01$ & $5.11$ & $4.35$ &  &  &  &  &  &  &  \\
      \hline
      $2^{++}$ & & $11$ & $12$ & $22$ &  &  &  &  &  &  &  \\
      $2^{++}_{\rm I}$ & $12981$ & $2.50$ & $-4.81$ & $9.23$ &  &  &  &  &  &  &  \\
      $2^{++}_{\rm II}$ & $12860$ & $9.66$ & $6.10$ & $3.85$ &  &  &  &  &  &  &  \\
      \hline
      $1^{+-}$ & & $11$ & $12$ & $13$ & $14$ & $22$ & $23$ & $24$ & $33$ & $34$ & $44$ \\
      $1^{+-}_{\rm I}$ & $12987$ & $0.0776$ & $-0.0619$ & $0.724$ & $-0.520$ & $0.0494$ & $-0.578$ & $0.415$ & $6.76$ & $-4.86$ & $3.49$ \\
      $1^{+-}_{\rm II}$ & $12970$ & $0.110$ & $0.178$ & $0.614$ & $0.852$ & $0.289$ & $0.996$ & $1.38$ & $3.44$ & $4.77$ & $6.61$ \\
      $1^{+-}_{\rm III}$ & $12826$ & $0.0338$ & $0.576$ & $-0.0720$ & $-0.0823$ & $9.82$ & $-1.23$ & $-1.40$ & $0.154$ & $0.176$ & $0.201$ \\
      $1^{+-}_{\rm IV}$ & $12780$ & $9.95$ & $0.0747$ & $-0.785$ & $-1.07$ & $0.000560$ & $-0.00589$ & $-0.00799$ & $0.0620$ & $0.0840$ & $0.114$ \\
    \end{tabular}
  \end{ruledtabular}
\end{table}

With the LDMEs specified, we take $m_c=1.5~\mathrm{GeV}$ and
$m_b=4.9~\mathrm{GeV}$ for the numerical evaluation of the SDCs. To compute the
inclusive cross section in Eq.~\eqref{QCD:factorization:theorem}, we adopt the \texttt{CT18LO} PDF set
together with its running coupling, $\alpha_s(M_Z)=0.135$~\cite{Yan:2022pzl},
and consider $pp$ collisions at $\sqrt{s}=13~\mathrm{TeV}$ with $\abs{y}\le 2.2$
and $10\le p_T\le 60~\mathrm{GeV}$. The renormalization and factorization scales
are set to $\mu_R=\mu_F=m_T$, where $m_T\equiv\sqrt{M^2+p_T^2}$, with the scale
uncertainty estimated by varying both scales simultaneously over
$[m_T/2,2m_T]$.

\subsection{Cross sections}

\begin{table}[tbp]
  \caption{Integrated cross sections $\sigma$ (in pb) and projected event numbers
    $N$ (with an integrated luminosity of $3~\mathrm{ab}^{-1}$, in units of $10^6$) of all the $\Tbc$ states for $10\le p_T\le60~\mathrm{GeV}$ and $\abs{y}\le2.2$ at $\sqrt s=13~\mathrm{TeV}$.
    The central values correspond to $\mu=m_T$, and the upper and lower deviations to $\mu=m_T/2$ and
  $2m_T$.}
  \label{tab:sigma:all}
  \renewcommand{\arraystretch}{1.35}
  \begin{ruledtabular}
    \begin{tabular}{ccccc}
      State & \multicolumn{2}{c}{Model I} & \multicolumn{2}{c}{Model II} \\
      \cline{2-3}\cline{4-5}
      & $\sigma$ & $N/10^6$ & $\sigma$ & $N/10^6$ \\
      \hline
      $0^{++}_{\rm I}$ & $16^{+13}_{-7}$ & $48^{+39}_{-20}$ & $34^{+27}_{-14}$ & $100^{+80}_{-40}$ \\
      $0^{++}_{\rm II}$ & $2.7^{+2.2}_{-1.1}$ & $8.1^{+6.5}_{-3.4}$ & $7.3^{+5.9}_{-3.1}$ & $22^{+18}_{-9}$ \\
      $0^{++}_{\rm III}$ & $0.24^{+0.19}_{-0.10}$ & $0.71^{+0.57}_{-0.30}$ & $6.9^{+5.6}_{-2.9}$ & $21^{+17}_{-9}$ \\
      $0^{++}_{\rm IV}$ & $0.098^{+0.079}_{-0.041}$ & $0.29^{+0.24}_{-0.12}$ & $3.1^{+2.5}_{-1.3}$ & $9.3^{+7.5}_{-4.0}$ \\
      \hline
      $1^{++}_{\rm I}$ & $4.5^{+3.8}_{-1.9}$ & $14^{+11}_{-6}$ & $8.3^{+6.8}_{-3.5}$ & $25^{+20}_{-11}$ \\
      $1^{++}_{\rm II}$ & $0.0047^{+0.0039}_{-0.0020}$ & $0.014^{+0.012}_{-0.006}$ & $6.8^{+5.6}_{-2.9}$ & $21^{+17}_{-9}$ \\
      \hline
      $2^{++}_{\rm I}$ & $25^{+21}_{-11}$ & $76^{+62}_{-32}$ & $82^{+67}_{-35}$ & $240^{+200}_{-100}$ \\
      $2^{++}_{\rm II}$ & $0.023^{+0.019}_{-0.010}$ & $0.070^{+0.057}_{-0.030}$ & $34^{+28}_{-14}$ & $100^{+80}_{-40}$ \\
      \hline
      $1^{+-}_{\rm I}$ & $0.17^{+0.12}_{-0.07}$ & $0.51^{+0.36}_{-0.20}$ & $0.57^{+0.40}_{-0.23}$ & $1.7^{+1.2}_{-0.7}$ \\
      $1^{+-}_{\rm II}$ & $0.053^{+0.037}_{-0.021}$ & $0.16^{+0.11}_{-0.06}$ & $0.47^{+0.33}_{-0.19}$ & $1.4^{+1.0}_{-0.6}$ \\
      $1^{+-}_{\rm III}$ & $0.0039^{+0.0028}_{-0.0016}$ & $0.012^{+0.008}_{-0.005}$ & $0.010^{+0.007}_{-0.004}$ & $0.031^{+0.022}_{-0.012}$ \\
      $1^{+-}_{\rm IV}$ & $0.0012^{+0.0009}_{-0.0005}$ & $0.0037^{+0.0026}_{-0.0015}$ & $0.0061^{+0.0043}_{-0.0024}$ & $0.018^{+0.013}_{-0.007}$ \\
    \end{tabular}
  \end{ruledtabular}
\end{table}

Table~\ref{tab:sigma:all} summarizes our predictions for the integrated cross
sections and projected event yields of all $S$-wave $\Tbc$ states. Each $J^{PC}$
sector contains multiple states (four for $0^{++}$ and $1^{+-}$, and two for
$1^{++}$ and $2^{++}$),\footnote{These states arise from diagonalizing the
  four-body Hamiltonian in the corresponding color-spin configuration space,
  whose dimension matches the number of independent local operators in
Eq.~\eqref{NRQCD:composite:operators}.} ordered by decreasing cross section. Focusing first on
the states $J^{PC}_{\rm I}$ with the largest cross section in each sector, both
potential models exhibit a clear $J^{PC}$ hierarchy: the $0^{++}$ and $2^{++}$
channels dominate at around $10$-$100~\mathrm{pb}$, followed by the $1^{++}$
channel roughly an order of magnitude lower, while the $C$-odd $1^{+-}$ channel
is strongly suppressed to $\mathcal{O}(0.1~\mathrm{pb})$.

These relative rates can be understood directly from the SDCs established in
Sec.~\ref{sec:sdes}. Since $F^{[1^{++}]}_{8[11],8[11]}$ and
$F^{[2^{++}]}_{8[11],8[11]}$ are the sole nonvanishing SDCs for $1^{++}$ and
$2^{++}$, and $F^{[0^{++}]}_{8[11],8[11]}$ overwhelmingly dominates the $0^{++}$
sector, each $C$-even cross section is essentially proportional to a single
LDME, $\expval{O^{(J^{++})}_{8[11],8[11]}}$:
\beq
\frac{\sigma(\Tbc^{(J^{++})})}{\expval{O_{8[11],8[11]}^{(J^{++})}}}\approx
\begin{cases}
  1.3\times10^4~\mathrm{pb}/\mathrm{GeV}^{9}, & J=0,\\
  1.6\times10^3~\mathrm{pb}/\mathrm{GeV}^{9}, & J=1,\\
  8.8\times10^3~\mathrm{pb}/\mathrm{GeV}^{9}, & J=2,
\end{cases}
\label{eq:sigma:single}
\eeq
evaluated at $\mu=m_T$. The ordering among the $C$-even
channels then follows directly from Eq.~\eqref{eq:sigma:single}: the $1^{++}$ SDC is
much smaller than those of $0^{++}$ and $2^{++}$, whereas the $2J+1$ factor in the $2^{++}$ LDME compensates for its slightly smaller SDC and
brings the $2^{++}$ rate slightly above that of $0^{++}$. A similar pattern
holds in the $1^{+-}$ sector, where the dominance of
$F^{[1^{+-}]}_{8[01],8[01]}$ makes the cross sections largely governed by
$\expval{O^{(1^{+-})}_{8[01],8[01]}}$, while the additional $p_T^{-2}$
suppression of the $C$-odd SDCs accounts for the much smaller $1^{+-}$ rates.

On the nonperturbative side, the predicted rates are highly sensitive to the
LDMEs, and in particular to each state's overlap with the dominant
$\mathbf{8}\otimes\mathbf{8}$ configuration. Comparing the most strongly produced state $J^{PC}_{\rm I}$ of each model,
Model~II predicts cross sections larger than
those of Model~I by factors of $2-3$. For the subleading states ({\rm II}-{\rm IV}),
the weaker overlap with the dominant $\mathbf{8}\otimes\mathbf{8}$ configuration
leads to even stronger model dependence, with suppressions of up to two to three
orders of magnitude in Model~I versus much milder spreads for the $C$-even
states in Model~II.

Assuming an integrated luminosity of $3~\mathrm{ab}^{-1}$ at the LHC, the
predicted cross sections correspond to roughly $10^7$-$10^8$ produced events
for the dominant $C$-even states and $\mathcal{O}(10^6)$ events for the
$1^{+-}$ state, indicating substantial production yields at the LHC.

\subsection{$p_T$ and $y$ distributions}

\begin{figure*}[tbp]
  \centering
  \includegraphics[width=0.49\linewidth]{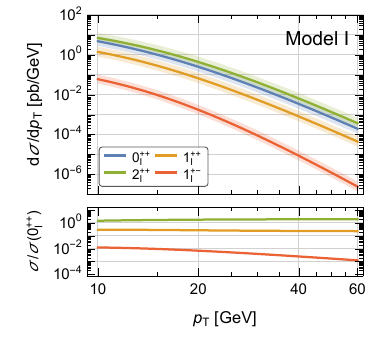}\hfill
  \includegraphics[width=0.49\linewidth]{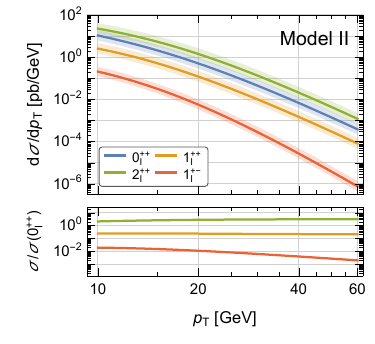}
  \caption{The $p_T$ spectra of the dominant state (labeled by $\mathrm{I}$) of each $J^{PC}$ sector at
    $\sqrt s=13~\mathrm{TeV}$ with $\abs{y}\le2.2$, predicted from Model~I (left) and Model~II
    (right).
    The colors distinguish the $J^{PC}$ sectors, and the bands represent the variation over
    $\mu=m_T/2$, $m_T$ and $2m_T$.
    The lower panels show the ratio of each spectrum to that of $0^{++}_{\rm I}$, where the bands are
  obtained from the ratios evaluated at the three scales.}
  \label{fig:pt:models}
\end{figure*}

We also present predictions for the differential distributions of the tetraquark production cross sections as functions of the transverse momentum $p_T$ and rapidity $y$. In the following, we focus on the states with the largest production cross sections in each $J^{PC}$ sector, while the distributions for the other states are provided in Appendix~\ref{app:allstates}.

The $p_T$ distributions predicted by the two models are shown in Fig.~\ref{fig:pt:models}. As expected, the cross sections decrease rapidly with increasing $p_T$. In particular, the region $10\leq p_T\leq20~\mathrm{GeV}$ accounts for about $93$-$94\%$ of the cross sections of the dominant $C$-even states.

\begin{figure*}[tbp]
  \centering
  \includegraphics[width=0.49\linewidth]{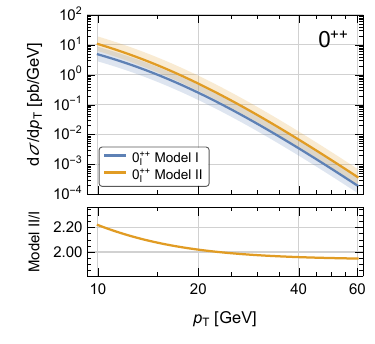}\hfill
  \includegraphics[width=0.49\linewidth]{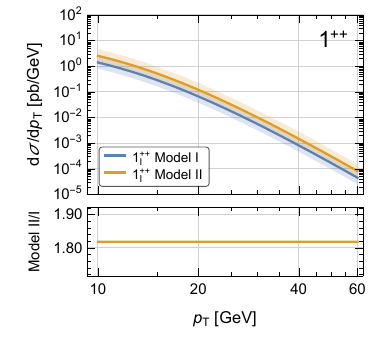}\\[6pt]
  \includegraphics[width=0.49\linewidth]{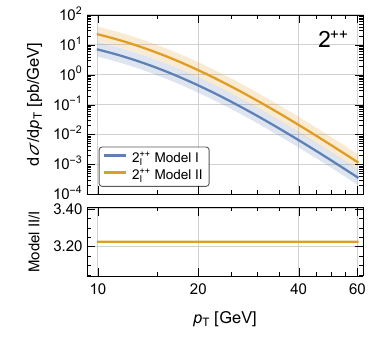}\hfill
  \includegraphics[width=0.49\linewidth]{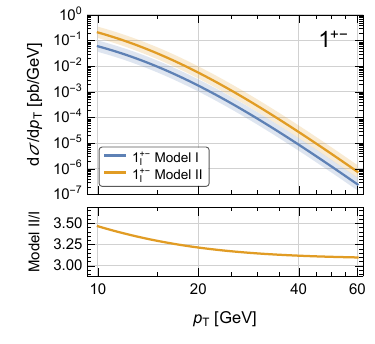}
  \caption{Comparison of the $p_T$ spectra of the dominant state (labeled by $\mathrm{I}$) of each $J^{PC}$
    sector between Model~I (blue) and Model~II (orange), at $\sqrt s=13~\mathrm{TeV}$ with
    $\abs{y}\le2.2$.
    The bands are as in Fig.~\ref{fig:pt:models}.
    The lower panels show the ratio of Model~II to Model~I; its scale dependence is below $0.1\%$ and
  invisible.}
  \label{fig:pt:jpc}
\end{figure*}

It is also instructive to compare the $p_T$ distributions obtained from the two models, as shown in Fig.~\ref{fig:pt:jpc}, where the ratios of the Model~II predictions to the corresponding Model~I predictions are also presented. We find that the two models yield very similar $p_T$ distributions. Specifically, the ratio of the Model~II to Model~I predictions is approximately $2$-$3$ and exhibits only a weak dependence on $p_T$. Moreover, this ratio is practically free of scale uncertainties. For $1^{++}$ and $2^{++}$, this follows identically from the fact that only $8[11]$ contributes, so the LDMEs cancel in the shape and leave a strictly constant ratio. Even for $0^{++}$ and $1^{+-}$, where multiple operators and interference terms enter, the overwhelming dominance of $8[11]$ and $8[01]$, respectively, ensures that the potential-model dependence of the dominant states still affects mainly the overall normalization rather than the $p_T$ shape.

\begin{figure*}[tbp]
  \centering
  \includegraphics[width=0.49\linewidth]{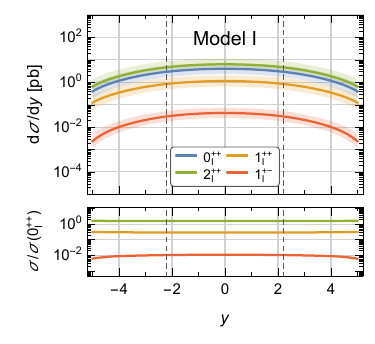}\hfill
  \includegraphics[width=0.49\linewidth]{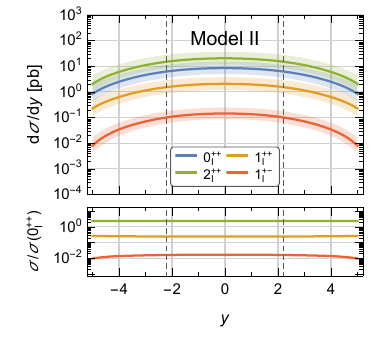}
  \caption{The rapidity distributions of the states of Fig.~\ref{fig:pt:models}, integrated over
    $10\le p_T\le60~\mathrm{GeV}$ at $\sqrt s=13~\mathrm{TeV}$, predicted from Model~I (left) and
    Model~II (right).
    The bands and the lower panels are as in Fig.~\ref{fig:pt:models}.
  The dashed lines mark $\abs{y}=2.2$.}
  \label{fig:y:models}
\end{figure*}

The rapidity distributions are presented in Fig.~\ref{fig:y:models}. We find that the production cross sections are largest at central rapidities and decrease as $|y|$ increases. In particular, the cross sections at $y=2.2$ and $y=4$ are approximately $70\%$ and $30\%$ of their values at $y=0$, respectively.

Furthermore, the rapidity distributions predicted by the two models exhibit very similar shapes for all the tetraquark states, with the dominant contributions arising from the central rapidity region. Specifically, we find that
$\sigma(|y|\leq 2.2)/\sigma(|y|\leq 5)\sim 0.7$ for all states. As observed for the $p_T$ distributions, the ratio of the Model~II to Model~I predictions is approximately $2$-$3$ and shows only a weak dependence on $y$.

\section{Summary}
\label{sec:summary}

We have studied the inclusive production of compact $S$-wave mixed-flavor fully heavy tetraquarks $\Tbc$ at the LHC. Within the NRQCD factorization framework, we constructed the complete basis of NRQCD production operators at lowest order in the heavy-quark velocity $v$ for the $J^{PC}=0^{++},1^{++},1^{+-},2^{++}$ channels. The short-distance coefficients were determined via perturbative matching at lowest order in $\alpha_s$ for production at finite transverse momentum, and the long-distance matrix elements were estimated using wave functions from two potential models.

The production rates exhibit a clear hierarchy among the spin and color configurations. For each $C$-even channel, the dominant contribution arises from two color-octet spin-triplet heavy-quark pairs, such that the rate is largely governed by a single long-distance matrix element. For the $C$-odd $1^{+-}$ channel, the dominant configuration instead consists of a color-octet spin-singlet $b\bar b$ pair and a color-octet spin-triplet $c\bar c$ pair.

For $pp$ collisions at $\sqrt{s}=13~\mathrm{TeV}$, the cross sections integrated over $10\le p_T\le 60~\mathrm{GeV}$ and $\abs{y}\le 2.2$ reach $\mathcal{O}(10\text{--}100)~\mathrm{pb}$ for the $0^{++}$ and $2^{++}$ channels and $\mathcal{O}(5\text{--}10)~\mathrm{pb}$ for the $1^{++}$ channel, while the $1^{+-}$ channel is suppressed to $\mathcal{O}(0.1~\mathrm{pb})$. The choice of potential model changes the overall normalization by a factor of $2$--$3$ for the dominant states, and affects the shapes of the $p_T$ and rapidity distributions only mildly. In particular, the steep falloff of the $p_T$ spectra concentrates most of the integrated cross section near the lower end of the selected $p_T$ range.

The predicted production rates render the $0^{++}$ and $2^{++}$ channels particularly promising for searches at the LHC. Since the $S$-wave $\Tbc$ masses in both potential models lie above the $J/\psi\,\Upsilon(1S)$ and $B_c^{(*)+}B_c^{(*)-}$ thresholds, these states can decay via strong transitions into quarkonium or $B_c^{(*)}$ pairs. Experimentally, the golden discovery channel is $\Tbc\to J/\psi\,\Upsilon(1S)\to\mu^+\mu^-\mu^+\mu^-$, which is $S$-wave allowed for all three $C$-even sectors ($0^{++}$, $1^{++}$, and $2^{++}$) and provides a clean four-muon signature analogous to the di-$J/\psi$ mode in which $X(6900)$ was observed. Compared with $T_{4c}$ production~\cite{Feng:2023agq}, the predicted $0^{++}$ and $2^{++}$ $\Tbc$ cross sections are smaller by one to two orders of magnitude. With $\mathcal{O}(10^7\text{--}10^8)$ produced events expected at $3~\mathrm{ab}^{-1}$, the $J/\psi\,\Upsilon(1S)\to4\mu$ channel offers promising discovery prospects for $C$-even $\Tbc$ states at the LHC, while $B_c^{(*)+}B_c^{(*)-}$ final states and the $C$-odd $1^{+-}$ modes ($\eta_c\,\Upsilon(1S)$ and $J/\psi\,\eta_b$) remain experimentally much more challenging.

\begin{acknowledgments}

  We are grateful to Ming-Sheng Liu for providing the spatial wave functions at the origin of Ref.~\cite{Wang:2026gch}. We also acknowledge the use of LLM in implementing the four-body potential-model solver for Model~I and adapting existing codes for mixed-flavor tetraquark production.

  The work of F.~F. is supported by the NSFC under Grant No.~12275353.
  The work of Y.~J. is supported in part by the NSFC under Grant No.~12475090.
  The work of W.-L.~S. is supported by the NSFC under Grant No.~12375079.
  The work of J.-Y.~Z. is supported by the U.S. Department of Energy (DoE), Office of Science, Office of Nuclear Physics, under Contract No.~89243126CSC000213.

\end{acknowledgments}

\appendix

\section{Diquark-antidiquark basis and the $T_{4c}$ limit}
\label{app:diquark}

In the diquark-antidiquark basis $(bc)(\bar b\bar c)$, the four-quark NRQCD local operators
read
\begin{subequations}
  \begin{align}
    &\mathcal{O}^{(0)}_{C[00]}=\frac{1}{2}\,
    [\psi_b^{aT}(i\sigma^2)\psi_c^{b}]\,[\chi_b^{c\dagger}(i\sigma^2)\chi_c^{d*}]\;\mathcal{C}^{ab;cd}_C,
    \\
    &\mathcal{O}^{(0)}_{C[11]}=-\frac{1}{2\sqrt3}\,
    [\psi_b^{aT}(i\sigma^2)\sigma^i\psi_c^{b}]\,[\chi_b^{c\dagger}\sigma^i(i\sigma^2)\chi_c^{d*}]\;\mathcal{C}^{ab;cd}_C,
    \\
    &\mathcal{O}^{i;(1)}_{C[01]_\pm}=\frac{1}{2\sqrt2}\Big\{
      [\psi_b^{aT}(i\sigma^2)\psi_c^{b}]\,[\chi_b^{c\dagger}\sigma^i(i\sigma^2)\chi_c^{d*}]
    \pm[\psi_b^{aT}(i\sigma^2)\sigma^i\psi_c^{b}]\,[\chi_b^{c\dagger}(i\sigma^2)\chi_c^{d*}]\Big\}\;
    \mathcal{C}^{ab;cd}_C,
    \\
    &\mathcal{O}^{i;(1)}_{C[11]}=\frac{i}{2\sqrt2}\,\epsilon^{ijk}\,
    [\psi_b^{aT}(i\sigma^2)\sigma^j\psi_c^{b}]\,[\chi_b^{c\dagger}\sigma^k(i\sigma^2)\chi_c^{d*}]\;\mathcal{C}^{ab;cd}_C,
    \\
    &\mathcal{O}^{ij;(2)}_{C[11]}=\frac{1}{2}\,\Gamma^{ij;kl}\,
    [\psi_b^{aT}(i\sigma^2)\sigma^k\psi_c^{b}]\,[\chi_b^{c\dagger}\sigma^l(i\sigma^2)\chi_c^{d*}]\;\mathcal{C}^{ab;cd}_C,
  \end{align}
  \label{NRQCD:dq:operators}
\end{subequations}
with the color tensors for the $\triplet$ and $\sextet$ configurations
\beq
\mathcal{C}^{ab;cd}_{3}=\frac{\delta^{ac}\delta^{bd}-\delta^{ad}\delta^{bc}}{\sqrt{2N_c(N_c-1)}},
\qquad
\mathcal{C}^{ab;cd}_{6}=\frac{\delta^{ac}\delta^{bd}+\delta^{ad}\delta^{bc}}{\sqrt{2N_c(N_c+1)}}.
\label{color:tensor:dq}
\eeq
The label $C[s_1s_2]$ specifies the color structure, together with the spins of the diquark and
antidiquark.
Since charge conjugation interchanges the diquark and the antidiquark, the combinations
$C[01]_\pm=(C[01]\pm C[10])/\sqrt2$ carry $C=\pm$, and $C[11]$ with $J=1$ is $C$-odd.
We order the operators as $(3[00],3[11],6[00],6[11])$ for $0^{++}$,
$(3[01]_-,3[11],6[01]_-,6[11])$ for $1^{+-}$, $(3[01]_+,6[01]_+)$ for $1^{++}$, and
$(3[11],6[11])$ for $2^{++}$.

The two bases are related by the Fierz transformation
\beq
\mathcal{O}_{K[S_1S_2]}=\sum_{C=3,6}\,\sum_{[s_1s_2]}R_{KC}\,
U^{(J^{PC})}_{[S_1S_2],[s_1s_2]}\,\mathcal{O}_{C[s_1s_2]},
\label{eq:fierz}
\eeq
with the color rotation
\beq
R=
\begin{pmatrix}\sqrt{\frac{N_c-1}{2N_c}}&\sqrt{\frac{N_c+1}{2N_c}}\\[4pt]
  \sqrt{\frac{N_c+1}{2N_c}}&-\sqrt{\frac{N_c-1}{2N_c}}
\end{pmatrix}
\xlongequal{N_c=3}
\begin{pmatrix}\frac{1}{\sqrt3}&\sqrt{\frac23}\\[4pt]\sqrt{\frac23}&-\frac{1}{\sqrt3}
\end{pmatrix}
\label{eq:fierz:color}
\eeq
in the orders $(1,8)$ and $(3,6)$, and the spin recoupling
\beq
U^{(0^{++})}=
\begin{pmatrix}\frac12&\frac{\sqrt3}{2}\\[2pt]\frac{\sqrt3}{2}&-\frac12
\end{pmatrix},\qquad
U^{(1^{+-})}=\frac{1}{\sqrt2}
\begin{pmatrix}-1&-1\\1&-1
\end{pmatrix},\qquad
U^{(1^{++})}=U^{(2^{++})}=1,
\label{eq:fierz:spin}
\eeq
in the orders $([00],[11])$ for $0^{++}$, and $([01],[10])$ and $([01]_-,[11])$ for $1^{+-}$.
Since the transformation is orthogonal, the wave functions at the origin transform in the same
way as the operators, while the LDME and SDC matrices transform with $R\otimes U$.
We have also computed the SDCs directly in the diquark-antidiquark basis, with the replacement
\beq
\bar u^a_i(p_b)\,\bar u^b_j(p_c)\,v^c_k(p_{\bar b})\,v^d_l(p_{\bar c})\to
\big(\mathsf{C}\,\Pi^{(s_1)}_{\mu}\big)^{ij}\big(\Pi^{(s_2)}_{\nu}\,\mathsf{C}\big)^{kl}
\mathcal{C}^{ab;cd}_C\,\mathcal{P}_J^{\mu\nu},
\label{eq:projector:dq}
\eeq
where $\mathsf{C}=i\gamma^2\gamma^0$ is the charge conjugation matrix, and verified at several rational phase-space points that the two sets
of SDCs are exactly related by Eq.~\eqref{eq:fierz}.
In this basis, the $1^{++}$ and $2^{++}$ SDC matrices have rank one along
$\hat e=(\sqrt{2/3},-\sqrt{1/3})$, the second row of Eq.~\eqref{eq:fierz:color}, so that every
diquark-antidiquark operator contributes, and the cross section of a $1^{++}$ or $2^{++}$ state is
proportional to
$\abs{\psi_{8[11]}(\mathbf 0)}^2=\abs{\sqrt{2/3}\,\psi_{3[s_1s_2]}(\mathbf 0)
-\sqrt{1/3}\,\psi_{6[s_1s_2]}(\mathbf 0)}^2$.
The relative sign between the $\triplet$ and $\sextet$ components of a state therefore decides
whether it is strongly produced or severely suppressed.
Even for unmixed $3[11]$ and $6[11]$ states in the $2^{++}$ channel, the
sextet-to-antitriplet cross-section ratio is half the corresponding LDME ratio
(from the squared overlaps $1/3$ and $2/3$ above), so the spatial wave functions
alone can reverse their ordering: the $2^{++}$ inputs of
Ref.~\cite{Yang:2026rah} give a ratio of about $2$, whereas the equal spin-one
radial inputs of Ref.~\cite{Liang:2025wbt} give $1/2$.

In the equal-mass limit $r=1/2$, our calculation reduces to $T_{4c}$
production, where only $3[11]$ and $6[00]$ survive by Fermi statistics.
Accounting for the identical-quark Wick contractions and state normalization
(a factor of $2$ in the amplitude), the factor of $1/2$ absent in the
operators of Refs.~\cite{Feng:2020riv,Feng:2023agq} (yielding a factor of $16$
in the LDMEs), and the equal contribution from quark-line-exchanged diagrams,
the SDCs of Ref.~\cite{Feng:2023agq} (defined via
$\dd\hat\sigma/\dd\hat t=(2M/m_c^{14})\,\mathrm{tr}\big(F[T_{4c}]\,\expval{O^{T_{4c}}}\big)$)
are related to ours by
\beq
F[T_{4c}]=\frac{m_c^{14}}{32\,M\,\mbar^{13}}\,F\Big|_{r=1/2}=\frac{1}{128}\,F\Big|_{r=1/2}
\label{eq:T4c:limit}
\eeq
for $3[11]$ ($J=0,1,2$), $6[00]$, and their interference. At representative
phase-space points, Eq.~\eqref{eq:T4c:limit} agrees with
Ref.~\cite{Feng:2023agq} for all five entries, including the interference sign.
Moreover, the $1^{++}$ SDCs vanish identically at $r=1/2$, even though the $b$
and $c$ quarks remain distinguishable.

A similar single-configuration dominance also appears in $T_{4c}$ once Fermi
antisymmetrization of the identical quarks is taken into account: the dominant
$0^{++}$ configuration becomes the antisymmetrized octet-octet combination
\beq
\ket{8[11]_A}=-\sqrt{\tfrac25}\,\ket{3[11]}-\sqrt{\tfrac35}\,\ket{6[00]},
\label{eq:8A}
\eeq
which dominates the $0^{++}$ $T_{4c}$ cross section (whereas in a meson-like
basis it spreads across all four configurations~\cite{Belov:2024qyi}).

\section{Distributions for all $\Tbc$ states}
\label{app:allstates}

\begin{figure*}[tbp]
  \centering
  \includegraphics[width=0.325\linewidth]{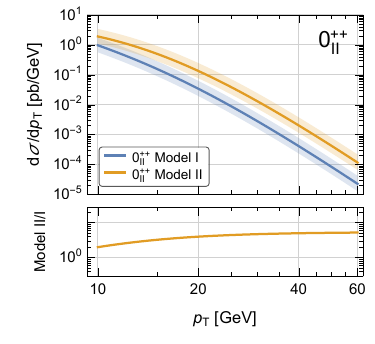}\hfill
  \includegraphics[width=0.325\linewidth]{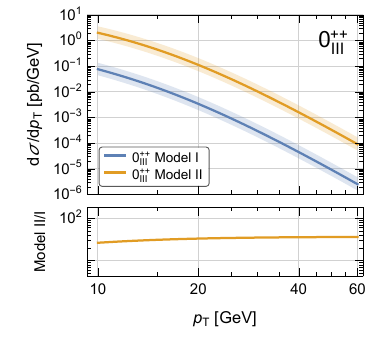}\hfill
  \includegraphics[width=0.325\linewidth]{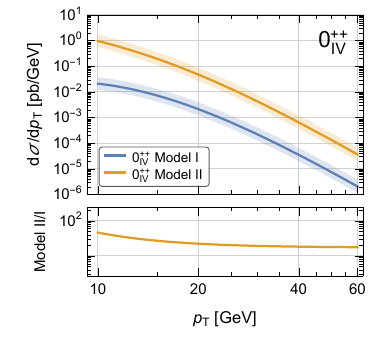}\\[4pt]
  \includegraphics[width=0.325\linewidth]{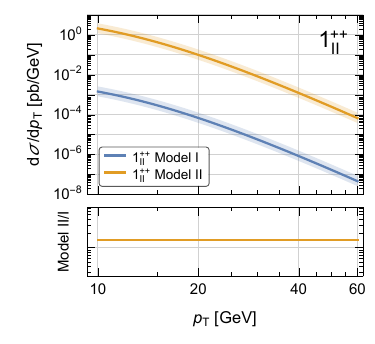}\hspace{0.0125\linewidth}
  \includegraphics[width=0.325\linewidth]{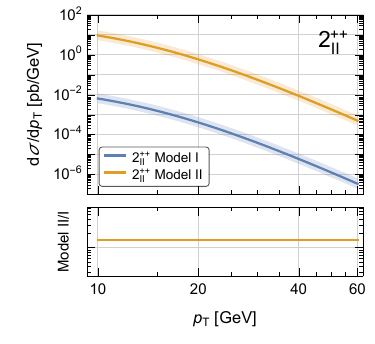}\hfill\mbox{}\\[4pt]
  \includegraphics[width=0.325\linewidth]{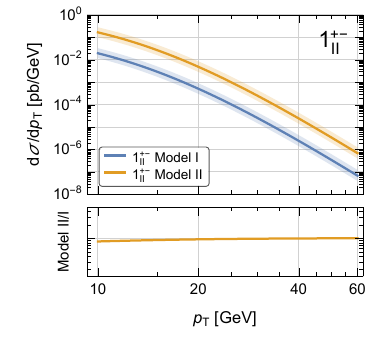}\hfill
  \includegraphics[width=0.325\linewidth]{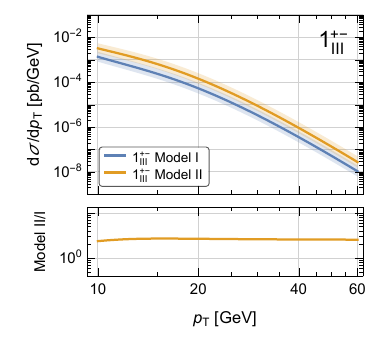}\hfill
  \includegraphics[width=0.325\linewidth]{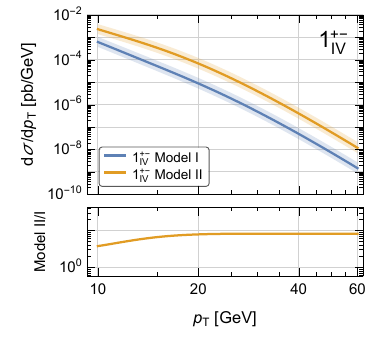}
  \caption{Same as Fig.~\ref{fig:pt:jpc}, but for the subleading states.}
  \label{fig:pt:sub}
\end{figure*}

\begin{figure*}[tbp]
  \centering
  \includegraphics[width=0.325\linewidth]{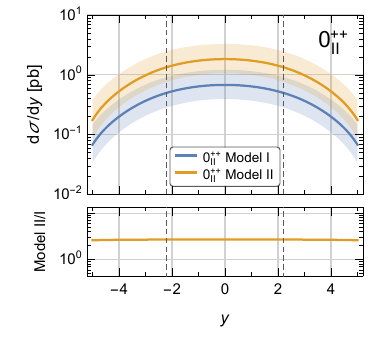}\hfill
  \includegraphics[width=0.325\linewidth]{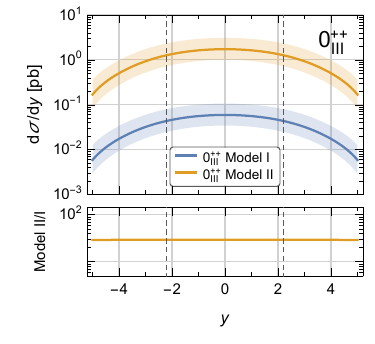}\hfill
  \includegraphics[width=0.325\linewidth]{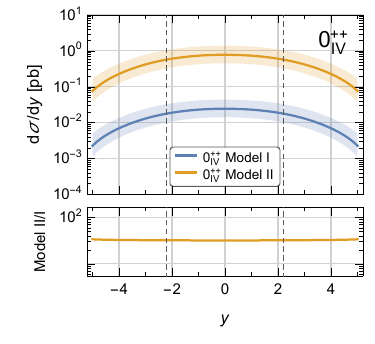}\\[4pt]
  \includegraphics[width=0.325\linewidth]{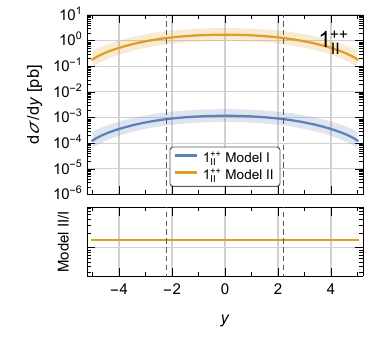}\hspace{0.0125\linewidth}
  \includegraphics[width=0.325\linewidth]{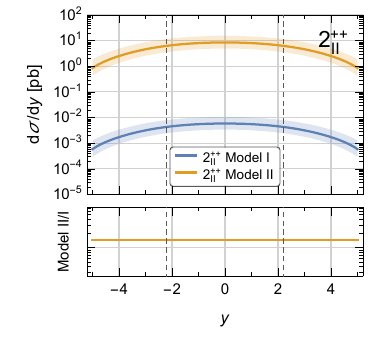}\hfill\mbox{}\\[4pt]
  \includegraphics[width=0.325\linewidth]{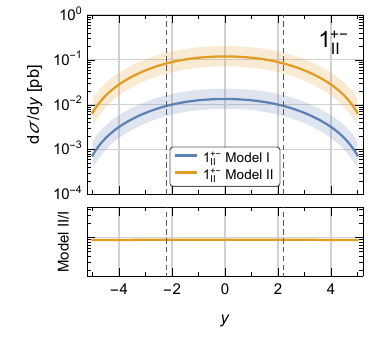}\hfill
  \includegraphics[width=0.325\linewidth]{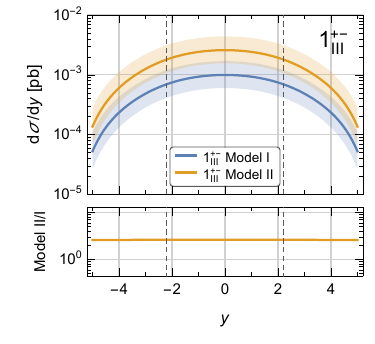}\hfill
  \includegraphics[width=0.325\linewidth]{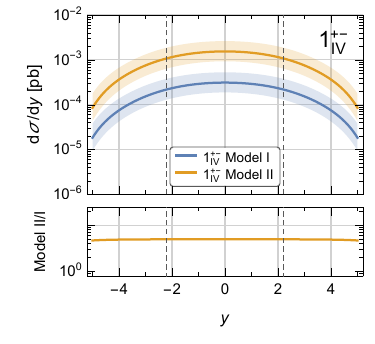}
  \caption{Comparison of the rapidity distributions for the subleading states between Model~I (blue) and Model~II (orange), integrated over $10\le p_T\le60~\mathrm{GeV}$ at $\sqrt s=13~\mathrm{TeV}$. The bands represent simultaneous scale variation from $m_T/2$ to $2m_T$, and the lower panels show the Model~II to Model~I ratio. The dashed lines mark $\abs{y}=2.2$.}
  \label{fig:y:sub}
\end{figure*}

\begin{figure*}[tbp]
  \centering
  \includegraphics[width=0.49\linewidth]{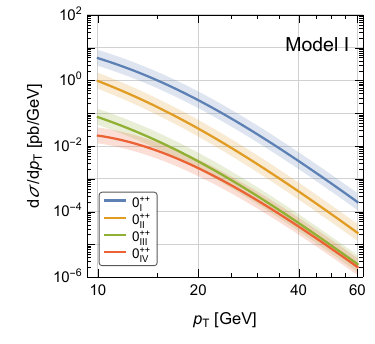}\hfill
  \includegraphics[width=0.49\linewidth]{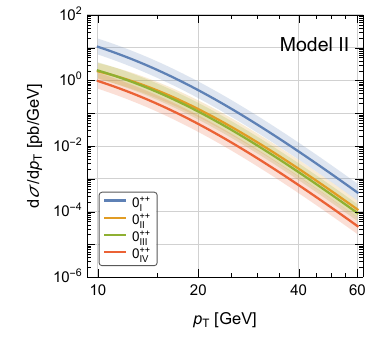}\\[6pt]
  \includegraphics[width=0.49\linewidth]{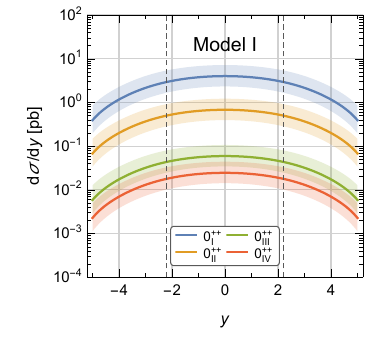}\hfill
  \includegraphics[width=0.49\linewidth]{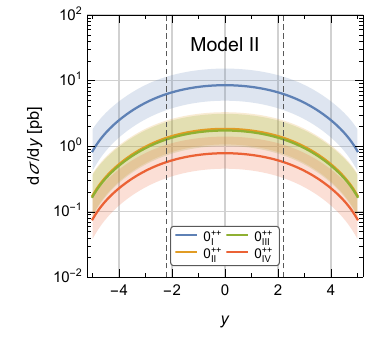}
  \caption{The $p_T$ spectra (top) and rapidity distributions (bottom) of the four $0^{++}$ states in Model~I (left) and Model~II (right), at $\sqrt s=13~\mathrm{TeV}$, for $\abs{y}\le2.2$ (top) and $10\le p_T\le60~\mathrm{GeV}$ (bottom). The bands are as in Fig.~\ref{fig:pt:models}.}
  \label{fig:all:0pp}
\end{figure*}

\begin{figure*}[tbp]
  \centering
  \includegraphics[width=0.49\linewidth]{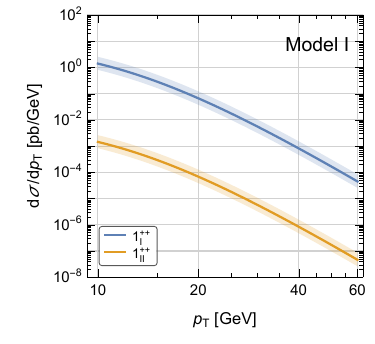}\hfill
  \includegraphics[width=0.49\linewidth]{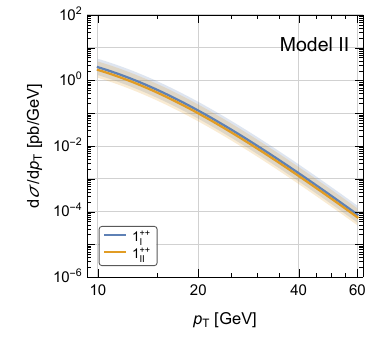}\\[6pt]
  \includegraphics[width=0.49\linewidth]{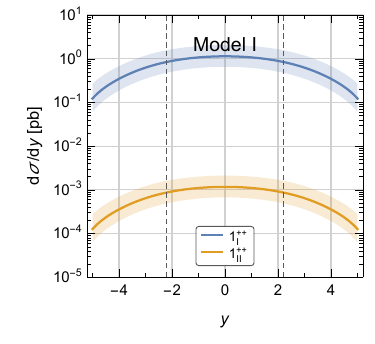}\hfill
  \includegraphics[width=0.49\linewidth]{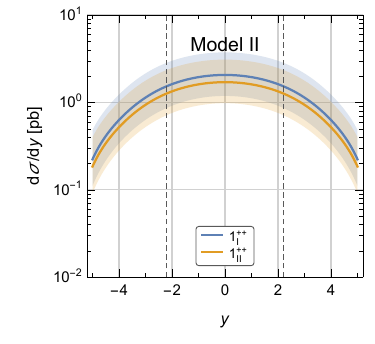}
  \caption{Same as Fig.~\ref{fig:all:0pp}, but for the two $1^{++}$ states.}
  \label{fig:all:1pp}
\end{figure*}

\begin{figure*}[tbp]
  \centering
  \includegraphics[width=0.49\linewidth]{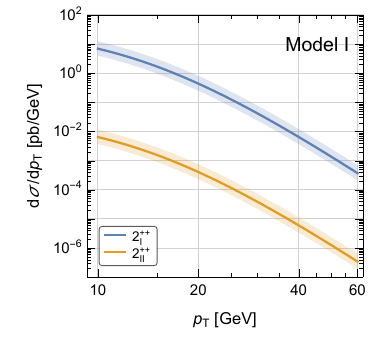}\hfill
  \includegraphics[width=0.49\linewidth]{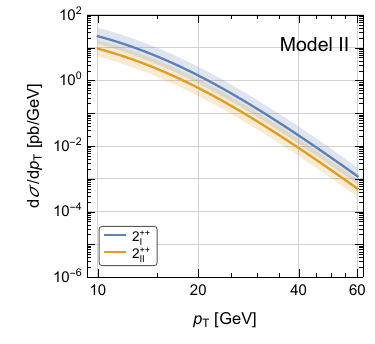}\\[6pt]
  \includegraphics[width=0.49\linewidth]{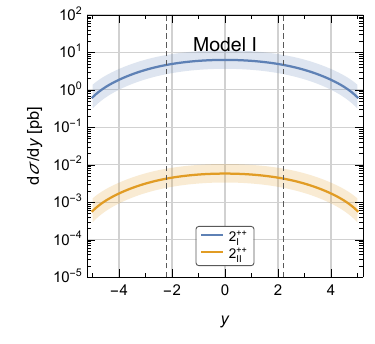}\hfill
  \includegraphics[width=0.49\linewidth]{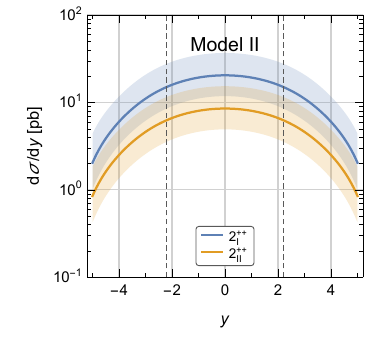}
  \caption{Same as Fig.~\ref{fig:all:0pp}, but for the two $2^{++}$ states.}
  \label{fig:all:2pp}
\end{figure*}

\begin{figure*}[tbp]
  \centering
  \includegraphics[width=0.49\linewidth]{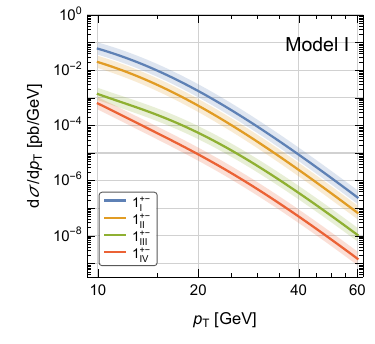}\hfill
  \includegraphics[width=0.49\linewidth]{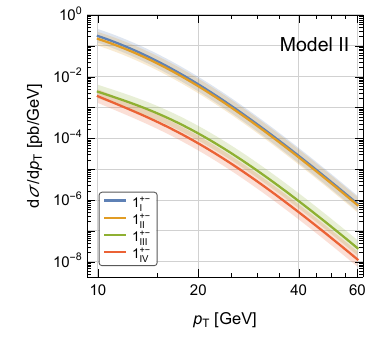}\\[6pt]
  \includegraphics[width=0.49\linewidth]{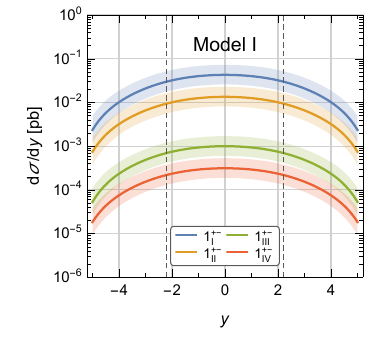}\hfill
  \includegraphics[width=0.49\linewidth]{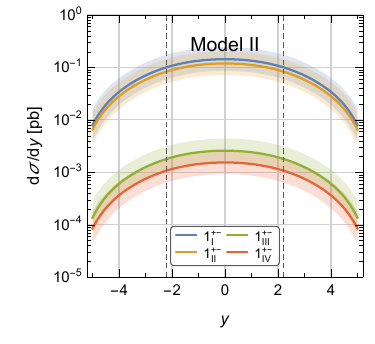}
  \caption{Same as Fig.~\ref{fig:all:0pp}, but for the four $1^{+-}$ states.}
  \label{fig:all:1pm}
\end{figure*}

The comparisons between the two models for the subleading states are shown in
Figs.~\ref{fig:pt:sub} and \ref{fig:y:sub}.
For $1^{++}$ and $2^{++}$, the ratio of the two models is again constant.
Finally, the distributions of all the states of each sector are compared in
Figs.~\ref{fig:all:0pp}-\ref{fig:all:1pm}.
Within the $1^{++}$ and $2^{++}$ sectors, the distributions of different states have identical
shapes, again due to the rank-one structure in Eq.~\eqref{eq:FO:so:rank:one}.

\clearpage
\bibliographystyle{apsrev4-1}
\bibliography{refs}

\end{document}